\documentclass[a4paper]{article}
\IfFileExists{lmodern.sty}{\usepackage{lmodern}}{}
\usepackage[margin=2.3cm]{geometry}
\usepackage{amsmath,amssymb}
\usepackage[thmmarks]{ntheorem}
\usepackage{indentfirst,cite,xcolor,booktabs,authblk}
\usepackage{enumitem,float}
\usepackage{makecell}
\usepackage{comment}
\numberwithin{equation}{section}

\floatstyle{ruled}
\newfloat{algorithm}{htbp}{loa}
\floatname{algorithm}{Algorithm}
\floatstyle{plain}

\newlength{\MPindent}
\newenvironment{algorithmic}[1][1]
  {\setlength{\MPindent}{0pt}%
   \begin{enumerate}[label=\footnotesize\arabic*:,
   leftmargin=2em,nosep]}
  {\end{enumerate}}

\newcommand{\Require}{\item[]\hspace*{-2em}\textbf{Require:}\ }
\newcommand{\Ensure}{\item[]\hspace*{-2em}\textbf{Ensure:}\ }
\newcommand{\State}{\item\hspace*{\MPindent}}
\newcommand{\Return}{\textbf{return}\ }
\newcommand{\For}[1]{\State\textbf{for} #1 \textbf{do}\addtolength{\MPindent}{1.5em}}
\newcommand{\If}[1]{\State\textbf{if} #1 \textbf{then}\addtolength{\MPindent}{1.5em}}
\newcommand{\EndIf}{\addtolength{\MPindent}{-1.5em}\State\textbf{end if}}
\newcommand{\EndFor}{\addtolength{\MPindent}{-1.5em}\State\textbf{end for}}

\usepackage[colorlinks,linkcolor=blue,citecolor=blue]{hyperref}

\makeatletter

\newcommand{\Rmnum}[1]{\expandafter\@slowromancap\romannumeral #1@}
\makeatother

\newtheorem{theorem}{Theorem}[section]

\newtheorem{corollary}[theorem]{Corollary}
\newtheorem{proposition}[theorem]{Proposition}

\newtheorem{question}[theorem]{Question}

{
\theoremstyle{plain}
\theorembodyfont{\normalfont}
\newtheorem{definition}[theorem]{Definition}
\newtheorem{example}[theorem]{Example}
\newtheorem{remark}[theorem]{Remark}
}

\newenvironment{proof}
{\par\noindent\textbf{\emph{Proof.}}\enspace\ignorespaces}
{\par}

\allowdisplaybreaks[4]

\definecolor{mydarkgreen}{RGB}{0,100,0}
\begin{document}

\title{\Large New Characterization of the Minimum Distance of Matrix-Product Codes and Related Quantum Error-Correcting Codes}
\author[1]{{\small{Meng Cao}} \thanks{E-mail address: \texttt{mengcaomath@126.com}}}
\author[1]{{\small{Kun Zhou}} \thanks{E-mail address: \texttt{kzhou@bimsa.cn} (corresponding author)}}

\affil[1]{\footnotesize{Beijing Institute of Mathematical Sciences and Applications, Beijing, 101408, China} }
\renewcommand*{\Affilfont}{\small\it}

\date{}
\maketitle

{\linespread{1.4}{

\vskip -7mm

\noindent {\small{{\bfseries{Abstract:}} Matrix-product (MP) codes have been widely used in the construction of various types of quantum error-correcting codes (QECCs).
A fundamental result in the theory of MP codes, due to {\"O}zbudak and Stichtenoth \cite{Ozbudak2002Note}, states that for any $N\times M$ matrix $A$ over $\mathbb{F}_q$ with rank $N$, the minimum distance $d_{\mathcal{C}(A)}$ of the MP code $\mathcal{C}(A):=[\mathcal{C}_1,\ldots,\mathcal{C}_N]\cdot A$ satisfies $d_{\mathcal{C}(A)}\geq d_0:=\min\{D_{i}(A)d_{i}\mid 1\leq i\leq N\}$, where $D_{i}(A)$ denotes the minimum distance of the linear code on $\mathbb{F}_{q}^{M}$ generated by the first $i$ rows of $A$, and $d_i$ denotes the minimum distance of the constituent code $\mathcal{C}_i$ for $1\leq i\leq N$.
In this paper, we provide the first exact characterization of the conditions under which the minimum distance lower bound $d_0$ for MP codes is attained or strictly exceeded. Specifically, we establish a necessary and sufficient condition for $d_{\mathcal{C}(A)}=d_0$, which is equivalent to deriving a necessary and sufficient condition for $d_{\mathcal{C}(A)}>d_0$. Using MP codes with $\tau$-optimal defining ($\tau$-OD) matrices, we propose a new method for constructing QECCs with minimum distance $d_{\mathcal{Q}}>d_0$. By this method, we provide $132$ QECCs whose minimum distances $d_{\mathcal{Q}}$ satisfy $d_{\mathcal Q}>\max\{d_0,d_{\mathrm L}\}$,
where $d_{\mathrm L}$ denotes the lower bound on the largest possible minimum distance of QECCs with the same alphabet size, length, and dimension, as listed in Grassl's database \cite{Grassl2024Bounds}.

\vspace{6pt}
\noindent {\small{{\bfseries{Keywords:}} Quantum error-correcting code (QECC); Matrix-product (MP) code; Minimum distance; Non-singular by columns (NSC) matrix; $\tau$-optimal defining ($\tau$-OD) matrix}}

\vspace{6pt}
\noindent {\small{{\bfseries{Mathematics Subject Classification (2020):}} 94B05, \ \ 11T71, \ \ 81P70}}}
\par}}}

\section{Introduction}\label{section1}
Quantum error-correcting codes (QECCs), which protect quantum information against noise and decoherence, play a fundamental role in quantum communication and computation. The study of QECCs dates back to 1995, when Shor \cite{Shor1995Scheme} introduced the first QECC with parameters $[[9,1,3]]_2$, demonstrating the feasibility of quantum error correction. In 1996, Steane \cite{Steane1996Errorcorrecting} constructed a $[[7,1,3]]_2$ QECC using classical linear codes.
Gottesman \cite{Gottesman1997Stabilizer} later developed the stabilizer formalism, which provides a general framework for constructing QECCs. Another important class of QECCs is topological stabilizer codes. Kitaev \cite{Kitaev2003Fault} introduced the toric code, establishing a connection between quantum error correction and topology. Surface codes, closely related to the toric code, have been extensively studied for fault-tolerant quantum computation (see, e.g., \cite{Fowler2012Surface}). These developments have greatly enriched the theory of quantum error correction.

Matrix-product (MP) codes \cite{Blackmore2001Matrix,Ozbudak2002Note} are a class of classical codes constructed from several shorter ones with a defining matrix.
An MP code over $\mathbb{F}_q$ is of the form $\mathcal{C}(A):=[\mathcal{C}_1,\ldots,\mathcal{C}_N]\cdot A$, where $\mathcal{C}_1,\ldots,\mathcal{C}_N$ are linear codes of the same length over $\mathbb{F}_q$, called the constituent codes, and $A$ is an $N\times M$ matrix over $\mathbb{F}_q$ of rank $N$, called the defining matrix. For $1\leq i\leq N$, let $D_i(A)$ denote the minimum distance of the linear code in $\mathbb{F}_q^M$ generated by the first $i$ rows of $A$, and let $d_i$ denote the minimum distance of $\mathcal{C}_i$. Several representative results on the minimum distance of MP codes are summarized as follows:
\begin{itemize}
\item [(1)] In 2001, Blackmore and Norton \cite{Blackmore2001Matrix} showed that if $A\in \mathbb{F}_{q}^{N\times M}$ is an non-singular by columns (NSC) matrix,
then the minimum distance $d_{\mathcal{C}(A)}$ of $\mathcal{C}(A)$ satisfies $d_{\mathcal{C}(A)}\geq \min\{(M-i+1)d_i\mid 1\leq i\leq N\}$.

\item [(2)] In 2002, {\"O}zbudak and Stichtenoth \cite{Ozbudak2002Note} extended the result in (1) to arbitrary full-row-rank defining matrices by
establishing the lower bound $d_{\mathcal{C}(A)}\geq \min\{D_i(A)d_i\mid 1\leq i\leq N\}$. When $A$ is NSC, we have $D_i(A)=M-i+1$ for all $1\leq i\leq N$, and thus this bound reduces to the one in \cite{Blackmore2001Matrix}.

\item [(3)] In 2009, Hernando, Lally, and Ruano \cite{Hernando2009Construction} proved that $d_{\mathcal{C}(A)}=\min\{D_i(A)d_i\mid 1\leq i\leq N\}$
whenever the constituent codes $\mathcal{C}_1,\ldots,\mathcal{C}_N$ are nested, i.e., $\mathcal{C}_1\supseteq\cdots\supseteq\mathcal{C}_N$.
This result provides a sufficient condition for the lower bound in (2) to be attained.
\end{itemize}

MP codes with a minimum distance lower bound $\min\{D_i(A)d_i\mid 1\leq i\leq N\}$, those with a minimum distance lower bound $\min\{(M-i+1)d_i\mid 1\leq i\leq N\}$ when $A$ is an NSC matrix, and those with minimum distance exactly equal to $\min\{D_i(A)d_i\mid 1\leq i\leq N\}$ when the constituent codes are nested
have been extensively employed to construct various types of QECCs with optimal, record-breaking, best-known, or relatively good parameters.
QECCs constructed from MP codes include, but are not limited to, conventional quantum stabilizer codes \cite{Cao2026TauOD,Liu2018On,Galindo2015New}, entanglement-assisted quantum error-correcting codes (EAQECCs) \cite{Cao2025Classical,Liu2019Entanglement}, asymmetric EAQECCs \cite{Liu2024Constructions}, quantum subsystem codes \cite{Liu2026subsystem}, optimal pure quantum $(r,\delta)$-locally repairable codes ($(r,\delta)$-LRCs) \cite{Cao2026Optimal,Cao2026Open,Galindo2025Optimal}, and optimal impure quantum $(r,\delta)$-LRCs \cite{Zhou2026Pur}.

The QECCs considered in this paper are conventional quantum stabilizer codes obtained via the Hermitian construction (to be reviewed in Proposition \ref{hermitian}). For convenience, we hereafter refer to them simply as QECCs.
The aforementioned results on the minimum distance of MP codes in \cite{Blackmore2001Matrix,Hernando2009Construction,Ozbudak2002Note} naturally motivate the following question, which is of fundamental interest in coding theory due to the importance of determining the minimum distance of linear codes, and is also relevant to the construction of QECCs with good parameters from MP codes.
\begin{question}\label{question1.1}
For general constituent codes $\mathcal{C}_1,\ldots,\mathcal{C}_N$ and full-row-rank defining matrices $A$, can we establish necessary and sufficient conditions under which the minimum distance $d_{\mathcal{C}(A)}$ of the MP code $\mathcal{C}(A):=[\mathcal{C}_1,\ldots,\mathcal{C}_N]\cdot A$ strictly exceeds or attains the lower bound $\min\{D_i(A)d_i\mid 1\leq i\leq N\}$?
\end{question}

The main contributions of this paper are as follows. In Section \ref{newcharacterization}, we provide an affirmative answer to Question \ref{question1.1}
by proposing a necessary and sufficient condition under which $d_{\mathcal{C}(A)}=\min\{D_i(A)d_i\mid 1\leq i\leq N\}$ (see Theorem \ref{theorem-equa}).
This is equivalent to establishing a necessary and sufficient condition for when $d_{\mathcal{C}(A)}>\min\{D_i(A)d_i\mid 1\leq i\leq N\}$.
For ease of comparison, Table \ref{table1} summarizes the results on the minimum distance $d_{\mathcal{C}(A)}$ of MP codes $\mathcal{C}(A)$ given in \cite{Blackmore2001Matrix,Ozbudak2002Note,Hernando2009Construction} and in Theorem \ref{theorem-equa}.
In Section \ref{QECCsfromMP}, we investigate the construction of QECCs from MP codes with $\tau$-optimal defining ($\tau$-OD) matrices.
In Theorem \ref{theorem-lift1}, we present an approach of constructing QECCs with minimum distance exceeding $\min\{(N-i+1)d_i\mid 1\leq i\leq N\}$.
Based on Corollary \ref{theorem-spec1}, we develop Algorithm \ref{algor} and use it to construct the $132$ QECCs listed in Table \ref{tab:mp-132}. Each of these QECCs improves the corresponding lower bound in Grassl's database \cite{Grassl2024Bounds}.

\begin{table}[htbp]
\centering
\small
\caption{Summary of results on the minimum distance $d_{\mathcal{C}(A)}$ of the MP code $\mathcal{C}(A)=[\mathcal{C}_{1},\ldots,\mathcal{C}_{N}]\cdot A$} \label{table1}
\vspace{4pt}
\renewcommand{\arraystretch}{1.1}
\begin{tabular}{@{}llll@{}}
\toprule
Reference & $\mathcal{C}_{1},\ldots,\mathcal{C}_{N}$ & $A$ & $d_{\mathcal{C}(A)}$ \\
\midrule
\cite{Blackmore2001Matrix} & General & NSC & $d_{\mathcal{C}(A)}\geq \min\{(M-i+1)d_{i}\mid 1\leq i\leq N\}$ \\
\cite{Hernando2009Construction} & $\mathcal{C}_1\supseteq \ldots\supseteq \mathcal{C}_{N}$ & Full-row-rank &
$d_{\mathcal{C}(A)}=\min\{D_{i}(A)d_{i}\mid 1\leq i\leq N\}$ \\
\cite{Ozbudak2002Note} & General & Full-row-rank & $d_{\mathcal{C}(A)}\geq \min\{D_{i}(A)d_{i}\mid 1\leq i\leq N\}$ \\
\hline
Thm. \ref{theorem-equa} & General & Full-row-rank &
\makecell[l]{
$d_{\mathcal{C}(A)}=\min\{D_{i}(A)d_{i}\mid 1\leq i\leq N\}$
iff (i) or (ii) of Thm. \ref{theorem-equa} holds, \\[3pt]
$d_{\mathcal{C}(A)}>\min\{D_{i}(A)d_{i}\mid 1\leq i\leq N\}$
iff neither (i) nor (ii) holds
} \\
  \bottomrule
  \end{tabular}
 \par\vspace{8pt}
  \begin{minipage}{\linewidth}
  \footnotesize
  \noindent\textit{Note.}
  For $1\leq i\leq N$, $D_i(A)$ denotes the minimum distance of the linear code in $\mathbb{F}_q^M$ generated by the first $i$ rows of $A$, while $d_i$ denotes the minimum distance of $\mathcal{C}_i$. By the Singleton bound, we have $D_i(A)\leq M-i+1$ for any full-row-rank matrix $A\in\mathbb{F}_q^{N\times M}$, and in particular, $D_i(A)=M-i+1$ for all $1\leq i\leq N$ if $A$ is an NSC matrix (see Definition \ref{defn}).
  \end{minipage}
\end{table}

\section{Preliminaries}\label{sec:pre}

In this section, we review some basic knowledge required in this paper, including linear codes and generalized Reed-Solomon (GRS) codes, matrix-product (MP) codes and related matrices, and quantum error-correcting codes (QECCs).

\subsection{Linear codes and generalized Reed-Solomon (GRS) codes}

Let $\mathbb{F}_{q}$ be the finite field with $q$ elements, where $q$ is a prime power. Let $\mathbb{F}_{q}^{k\times r}$ denote the set of all $k\times r$ matrices over $\mathbb{F}_{q}$. A \emph{linear code} $\mathcal{C}$ over $\mathbb{F}_{q}$ with length $n$, dimension $k$, and minimum (Hamming) distance $d$ is denoted by $[n,k,d]_{q}$, i.e., a $k$-dimensional subspace of the vector space $\mathbb{F}_{q}^{n}$. Here, the minimum distance $d$ is defined as
$d = \min \{\mathrm{wt}(\mathbf{c})\mid\mathbf{c} \in \mathcal{C}, \ \mathbf{c} \neq \mathbf{0}\}$, where $\mathrm{wt}(\mathbf{c})$ denotes the Hamming weight of $\mathbf{c}$, i.e., the number of nonzero components of $\mathbf{c}$. By the \textit{Singleton bound}, the minimum distance satisfies $d \leq n - k + 1$. A code achieving equality, i.e., $d = n - k + 1$, is called a \emph{maximum distance separable (MDS) code}. A nonzero codeword of a linear code $\mathcal{C}$ is called a \emph{minimum-weight codeword} if its (Hamming) weight equals the minimum distance of $\mathcal{C}$.

For $\mathbf{x}=(x_1,x_2,\ldots,x_n)$, $\mathbf{y}=(y_1,y_2,\ldots,y_n)\in\mathbb{F}_{q^{2}}^{n}$, their Hermitian inner product is defined as $\langle\mathbf{x},\mathbf{y}\rangle_{\mathrm{H}}=\sum_{i=1}^n x_i y_i^{q}$.
Let $\mathcal{C}$ be a linear code of length $n$ over $\mathbb{F}_{q^{2}}$. The \emph{Hermitian dual} of $\mathcal{C}$ is defined as
\begin{align*}
\mathcal{C}^{\perp_{\mathrm{H}}}=\left\{\mathbf{x}\in\mathbb{F}_{q^{2}}^{n}\mid
\langle\mathbf{x},\mathbf{y}\rangle_{\mathrm{H}}=0
\ \ \mathrm{for} \ \mathrm{all} \ \mathbf{y}\in \mathcal{C}\right\}.
\end{align*}
If $\mathcal{C}^{\perp_{\mathrm{H}}}\subseteq \mathcal{C}$, then the code $\mathcal{C}$ is called \emph{Hermitian dual-containing}.
Conversely, if $\mathcal{C}\subseteq \mathcal{C}^{\perp_{\mathrm{H}}}$, then the code $\mathcal{C}$ is called \emph{Hermitian self-orthogonal}.

Let $k$ and $n$ be positive integers satisfying $k\leq n\leq q$. Let $\mathbf{a}=(a_{1},\ldots,a_{n})$ and $\mathbf{v}=(v_{1},\ldots,v_{n})$, where $a_{1},\ldots,a_{n}$ are pairwise distinct elements of $\mathbb{F}_{q}$ and $v_{1},\ldots,v_{n}$ are nonzero elements of $\mathbb{F}_{q}$.
The \emph{generalized Reed-Solomon (GRS) code} of length $n$ and dimension $k$ associated with $\mathbf{a}$ and $\mathbf{v}$ is defined by
\begin{align*}
\mathrm{GRS}_{k}(\mathbf{a},\mathbf{v})=\{(v_{1}f(a_{1}),\ldots,v_{n}f(a_{n}))\mid f(x)\in \mathbb{F}_{q}[x], \ \mathrm{with}\ \mathrm{deg}(f(x))\leq k-1\}.
\end{align*}
This is an $[n,k,n-k+1]_q$ MDS code with generator matrix $G_k(\mathbf{a},\mathbf{v})=(v_j a_j^{i-1})_{1\leq i\leq k,\;1\leq j\leq n}$.

\subsection{Matrix-product (MP) codes and related matrices}
Matrix-product (MP) codes \cite{Blackmore2001Matrix,Ozbudak2002Note} are a family of long classical codes formed by combining several shorter ones with a defining matrix. A {\it MP code} over $\mathbb{F}_{q}$ can be represented as
\begin{align*}
\mathcal{C}(A):=[\mathcal{C}_{1},\ldots,\mathcal{C}_{N}]\cdot A,
\end{align*}
where $A=(a_{i,j})\in\mathbb{F}_{q}^{N\times M}$ with $N\leq M$ is its \emph{defining matrix}, and $\mathcal{C}_{1},\ldots,\mathcal{C}_{N}$ are linear codes of length $n$ over $\mathbb{F}_{q}$, called its \emph{constituent codes}. Every codeword $\mathbf{c}\in\mathcal{C}(A)$ can be represented as a row vector of length $Mn$ \cite{Blackmore2001Matrix}, namely
\begin{align*}
\mathbf{c}=[\mathbf{c}_{1},\mathbf{c}_{2},\ldots,\mathbf{c}_{N}](A\otimes I_n)
=\left(\sum_{i=1}^N a_{i,1}\mathbf{c}_{i},\sum_{i=1}^N a_{i,2}\mathbf{c}_{i},\ldots,\sum_{i=1}^N a_{i,M}\mathbf{c}_{i}\right),
\end{align*}
where $\mathbf{c}_{i}=(c_{1,i},c_{2,i},\ldots,c_{n,i})\in\mathcal{C}_{i}$ for $1\leq i\leq N$.

Let $\mathrm{Sym}_k$ denote the symmetric group on $k$ elements. If we define a permutation $\tau\in\mathrm{Sym}_{Mn}$ as
\begin{align*}
\tau(i+1+n(j-1))=iM+j, \;0\leq i\leq n-1,\ 1\leq j\leq M,
\end{align*}
then, by acting $\tau$ to the codeword $\mathbf{c}$, we obtain an equivalent code denoted by $\widetilde{\mathcal{C}(A)}$, whose codewords are as follows:
\begin{align}\label{eq-rowform}
\mathbf{\widetilde{c}}=\left(\sum_{i=1}^N c_{1,i}A_{i},\sum_{i=1}^N c_{2,i}A_{i},\ldots,\sum_{i=1}^N c_{n,i}A_{i}\right),
\end{align}
where $A_{i}$ is the $i$-th row of $A$ for $1\leq i\leq N$. The equivalent code $\widetilde{\mathcal{C}(A)}$ was used in many papers, e.g., \cite{Ozbudak2002Note,Hernando2009Construction}.

The following two propositions characterize the parameters of MP codes under different scenarios.

\begin{proposition}{\rm (\!\!\cite[Page 54]{Ozbudak2002Note})}\label{proposition1}
Let $\mathcal{C}_{i}$ be an $[n,t_{i},d_{i}]_{q}$ linear code for $1\leq i\leq N$, and let $A\in \mathbb{F}_{q}^{N\times M}$ be a full-row-rank matrix. Then, the MP code $\mathcal{C}(A):=[\mathcal{C}_{1},\ldots,\mathcal{C}_{N}]\cdot A$ is a linear code with parameters
\begin{align*}
\left[Mn,\sum_{i=1}^{N}t_{i},d_{\mathcal{C}(A)}\geq \min\{D_{i}(A)d_{i}\mid 1\leq i\leq N\}\right]_{q},
\end{align*}
where $D_{i}(A)$ denotes the minimum distance of the linear code on $\mathbb{F}_{q}^{M}$ generated by the first $i$ rows of $A$.
\end{proposition}

\begin{proposition}{\rm (\!\!\cite[Theorem 1]{Hernando2009Construction})}\label{nested-distance}
With the same notation as in Proposition \ref{proposition1}, if $\mathcal{C}_{1},\ldots ,\mathcal{C}_{N}$ are nested, i.e.,
$\mathcal{C}_1\supseteq \ldots\supseteq \mathcal{C}_{N}$, then the minimum distance $d_{\mathcal{C}(A)}$ of $\mathcal{C}(A)$ is $d_{\mathcal{C}(A)}=\min\{D_{i}(A)d_{i}\mid 1\leq i\leq N\}$.
\end{proposition}

\begin{definition}{\rm (\!\!\cite[Definition 3.1]{Blackmore2001Matrix})}\label{defn}
Let $A\in \mathbb{F}_{q}^{N\times M}$ with $N\leq M$. Denote by $A(j_{1},\ldots,j_{i})$ the submatrix formed by the first $i$ rows and the
$j_{1}$-th, $\ldots$, $j_{i}$-th columns of $A$, where $1\leq i\leq N$ and $1\leq j_{1}<\ldots< j_{i}\leq M$. If $A(j_{1},\ldots,j_{i})$ is invertible for all
$1\leq i\leq N$ and all ordered $i$-tuples $1\leq j_{1}<\ldots<j_{i}\leq M$, then the matrix $A$ is called \emph{non-singular by columns (NSC)}.
\end{definition}

For a full-row-rank matrix $A\in \mathbb{F}_{q}^{N\times M}$, the Singleton bound reveals that $D_{i}(A)\leq M-i+1$ for every $1\leq i\leq N$. By Definition \ref{defn}, if $A\in \mathbb{F}_{q}^{N\times M}$ is an NSC matrix, we have $D_{i}(A)=M-i+1$ for every $1\leq i\leq N$ and therefore obtain the following proposition.

\begin{proposition}{\rm (\!\!\cite[Theorem 3.7]{Blackmore2001Matrix})}\label{proposi}
Let $\mathcal{C}_{i}$ be an $[n,t_{i},d_{i}]_{q}$ linear code for $1\leq i\leq N$, and let $A\in \mathbb{F}_{q}^{N\times M}$ be NSC. Then, the MP code $\mathcal{C}(A):=[\mathcal{C}_{1},\ldots,\mathcal{C}_{N}]\cdot A$ is a linear code with parameters
\begin{align*}
\left[Mn,\sum_{i=1}^{N}t_{i},d_{\mathcal{C}(A)}\geq \min\{(M-i+1)d_{i}\mid 1\leq i\leq N\}\right]_{q}.
\end{align*}
\end{proposition}

An $N\times N$ matrix $B$ is called \emph{$\tau$-monomial} if it admits the factorization $B=DP_{\tau}$, where $D$ is an $N\times N$ invertible diagonal matrix, and $P_{\tau}$ is the $N\times N$ permutation matrix associated with the permutation $\tau\in{\rm Sym}_{N}$, whose $\tau(i)$-th row is the $i$-th row of the identity matrix for every $1\leq i\leq N$. Let us review the notion of $\tau$-OD matrices, a subclass of NSC matrices that was first introduced in \cite{Cao2024On} and subsequently classified formally into two types in \cite{Cao2025Entanglement}.

\begin{definition}{\rm (\!\!\cite[Sect. 5]{Cao2025Entanglement})}\label{tauOD}
Let $\tau\in{\rm Sym}_{N}$. A matrix $A$ is called \emph{$\tau$-optimal defining ($\tau$-OD)} if it belongs to one of the following two types:
\begin{itemize}[nosep]
\item [(1)] Type \textrm{I} $\tau$-OD matrices: $A\in\mathbb{F}_{q}^{N\times N}$ is NSC, and $AA^{\top}$ is a $\tau$-monomial matrix, where $A^{\top}=(a_{j,i})$
denotes the transpose of the matrix $A=(a_{i,j})$.

\item [(2)] Type \textrm{II} $\tau$-OD matrices: $A\in\mathbb{F}_{q^{2}}^{N\times N}$ is NSC, and $AA^{\dag}$ is a $\tau$-monomial matrix, where
$A^{\dag}=(a_{j,i}^{q})$ denotes the conjugate transpose of the matrix $A=(a_{i,j})$.
\end{itemize}
\end{definition}

\begin{remark}
Since we employ the Hermitian construction (to be reviewed in Proposition \ref{hermitian}) to construct QECCs from MP codes, we use only type II $\tau$-OD matrices among the two types introduced in Definition \ref{tauOD}. For brevity, we henceforth refer to type II $\tau$-OD matrices simply as $\tau$-OD matrices.
\end{remark}

\begin{proposition}{\rm (\!\!\cite[Page 7]{Zhang2015Quantum})}\label{lemma2.4}
Let $\mathcal{C}_{i}$ be a linear code of length $n$ over $\mathbb{F}_{q^{2}}$ for $1\leq i\leq N$, and let $A\in\mathbb{F}_{q^{2}}^{N\times N}$ be an invertible matrix. Then, the Hermitian dual of the MP code $\mathcal{C}(A):=[\mathcal{C}_{1},\ldots,\mathcal{C}_{N}]\cdot A$ is given by
\begin{align*}
\mathcal{C}(A)^{\bot_{\mathrm{H}}}=\big[\mathcal{C}_{1}^{\bot_{\mathrm{H}}},\ldots, \mathcal{C}_{N}^{\bot_{\mathrm{H}}}\big]\cdot (A^{-1})^{\dag}.
\end{align*}
\end{proposition}

\subsection{Quantum error-correcting codes (QECCs)}
We denote by $[[n,k,d]]_q$ a $q$-ary quantum error-correcting code (QECC) with minimum distance $d$, which is a $q^{k}$-dimensional subspace of $(\mathbb{C}^{q})^{\otimes n}\cong\mathbb{C}^{q^{n}}$ that encodes $k$ logical qudits into $n$ physical qudits. Such a QECC can detect up to $d-1$ errors and correct up to $\lfloor\frac{d-1}{2}\rfloor$ errors. The \emph{quantum Singleton bound} asserts that $2d\le n-k+2$. A QECC attaining this bound with equality is called a \emph{quantum MDS code}. For more information on QECCs, we refer the reader to \cite{Ashikhmin2001Nonbinary,Calderbank1998Quantum,Ketkar2006Nonbinary,Knill1997Theory,Gottesman1997Stabilizer,Grassl2004On,Rains1999Nonbinary}.

The Hermitian construction, proposed in \cite{Ashikhmin2001Nonbinary}, is a highly practical approach for deriving QECCs from classical codes.

\begin{proposition}{\rm (\!\!\cite{Ashikhmin2001Nonbinary}, Hermitian construction)}\label{hermitian}
Let $\mathcal{C}$ be an $[n,k,d]_{q^{2}}$ Hermitian dual-containing code. Then, there exists a QECC $\mathcal{Q}$ with parameters
$[[n,2k-n,d_{\mathcal{Q}}\geq d]]_{q}$, where
\begin{align*}
d_{\mathcal{Q}}&=\begin{cases}
d, & \mathrm{if}\ \mathcal{C}^{\bot_{\mathrm{H}}}=\mathcal{C},\\
\mathrm{wt}(\mathcal{C}\backslash\mathcal{C}^{\bot_{\mathrm{H}}}), & \mathrm{if}\ \mathcal{C}^{\bot_{\mathrm{H}}}\subsetneq\mathcal{C}.
\end{cases}
\end{align*}
Here, $\mathrm{wt}(\mathcal{C}\backslash\mathcal{C}^{\bot_{\mathrm{H}}})$ represents the minimum weight of all nonzero vectors in
$\mathcal{C}\backslash\mathcal{C}^{\bot_{\mathrm{H}}}$. The QECC $\mathcal{Q}$ is called \textit{pure} if $d_{\mathcal{Q}}=d$, and \textit{impure} otherwise.
\end{proposition}

\section{New characterization of the minimum distance of MP codes}\label{newcharacterization}

In this section, we give a new characterization of the minimum distance of MP codes.

\subsection{The set \texorpdfstring{$T_{k}(A)$}{Tk(A)} associated with a full-row-rank matrix}

We introduce the notation $T_{k}(A)$ associated with full-row-rank matrices $A$ over finite fields in the following definition.

\begin{definition}\label{defn-inv}
Let $A\in \mathbb{F}_{q}^{N\times M}$ be a full-row-rank matrix, and let $A_i$ denote the $i$-th row of $A$ for $1\leq i\leq N$.
For $1\leq k\leq N$, let $\mathcal{D}_{k}$ denote the linear code over $\mathbb{F}_q$ generated by the first $k$ rows of $A$.
For $2\leq k\leq N$, we define the set $T_{k}(A)$ associated with $A$ as
\begin{align}\label{eq-mqqaain}
T_{k}(A)=\Bigg\{(s_1,\ldots,s_{k-1})\in\mathbb{F}_{q}^{k-1}\ \Bigg| \ \sum_{j=1}^{k-1} s_j A_j+A_k \ \text{is a minimum-weight codeword of}\ \mathcal{D}_k\Bigg\}.
\end{align}
\end{definition}

\begin{example}
Consider the following $3\times 3$ matrix $A$ over $\mathbb{F}_{5}$:
\begin{align*}
A=
\begin{pmatrix}
1&1&1\\
1&2&3\\
1&4&4
\end{pmatrix}.
\end{align*}
\begin{itemize}
\item [1)] Let us first determine the set $T_{2}(A)$. Note that the code $\mathcal{D}_{2}$, generated by the first $2$ rows of $A$, is a $[3,2,2]_5$ MDS code.
Let $S_{i,j}$ denote the set of all minimum-weight codewords of $\mathcal{D}_{2}$ whose $i$-th and $j$-th positions are nonzero and whose remaining position is zero, where $1\leq i<j\leq 3$. Then, we derive
\begin{align*}
S_{1,2}=\{\lambda\mathbf{c}_1\mid\lambda\in \mathbb{F}_5^*\},\;S_{1,3}=\{\lambda\mathbf{c}_2\mid\lambda\in \mathbb{F}_5^*\},\;
S_{2,3}=\{\lambda\mathbf{c}_3\mid\lambda\in \mathbb{F}_5^*\},
\end{align*}
where $\mathbf{c}_1$, $\mathbf{c}_2$ and $\mathbf{c}_3$ are given by
$$\mathbf{c}_1=2A_1+A_2,\;\mathbf{c}_2=3A_1+A_2,\;
\mathbf{c}_3=4A_1+A_2.$$
By Eq. \eqref{eq-mqqaain}, we obtain $T_{2}(A)=\{2,3,4\}$.

\item [2)] Similarly, the set $T_3(A)$ is obtained as follows. Note that the code $\mathcal{D}_{3}$, generated by the matrix $A$, is a $[3,3,1]_5$ MDS code.
Let $S_{i}$ denote the set of all minimum-weight codewords of $\mathcal{D}_{3}$ whose $i$-th position is nonzero and whose other two positions are zero, where $1\leq i\leq 3$. Then, we derive
\begin{align*}
S_{1}=\{\lambda\mathbf{c}_1'\mid\lambda\in \mathbb{F}_5^*\},\;S_{2}=\{\lambda\mathbf{c}_2'\mid\lambda\in \mathbb{F}_5^*\},\;
S_{3}=\{\lambda\mathbf{c}_3'\mid\lambda\in \mathbb{F}_5^*\},
\end{align*}
where $\mathbf{c}_1'$, $\mathbf{c}_2'$ and $\mathbf{c}_3'$ are given by
$$\mathbf{c}_1'=3A_1+3A_3,\;\mathbf{c}_2'=2A_1+4A_2+4A_3,\;
\mathbf{c}_3'=A_1+A_2+3A_3.$$
By Eq. \eqref{eq-mqqaain}, we obtain $T_3(A)=\{(1,0),(\frac{1}{2},1),(\frac{1}{3},\frac{1}{3})\}=\{(1,0),(3,1),(2,2)\}$.
\end{itemize}
\end{example}

The following example illustrates that the set $T_k(A)$ can sometimes be an empty set for some $k$.

\begin{example}
Consider the following $3\times 3$ matrix $A$ over $\mathbb{F}_{2}$:
\begin{align*}
A=
\begin{pmatrix}
1&0&0\\
0&1&1\\
0&0&1
\end{pmatrix}.
\end{align*}
Then, the minimum distance of the code $\mathcal{D}_{2}$, generated by the first $2$ rows of $A$, is $1$.
Note that there is no $s\in \mathbb{F}_{2}$ such that $sA_1+A_2$ is a minimum-weight codeword of $\mathcal{D}_{2}$. Therefore, $T_2(A)=\emptyset$.
\end{example}

\subsection{The minimum distance of MP codes}

For an $N\times M$ matrix $A$ of rank $N$ over $\mathbb{F}_q$, denote
\begin{align}\label{d0}
d_0=\mathrm{min}\{D_{i}(A)d_i\mid 1\leq i\leq N\},
\end{align}
and furthermore define
\begin{align}\label{P}
P=\{2\leq i\leq N \mid D_{i}(A)d_i=d_0\},
\end{align}
where $D_{i}(A)$ is defined as in Proposition \ref{proposition1}.
Recall that the minimum distance $d_{\mathcal{C}(A)}$ of the corresponding MP code $\mathcal{C}(A)$ satisfies $d_{\mathcal{C}(A)}\geq d_0$, as shown in Proposition \ref{proposition1}. Naturally, one may ask, from the perspective of achieving higher error-correcting capability, when $d_{\mathcal{C}(A)}>d_0$.
Equivalently, this amounts to determining when $d_{\mathcal{C}(A)}=d_0$. The following theorem establishes a necessary and sufficient condition for the minimum distance of the MP code $\mathcal{C}(A)$ to equal $d_0$, thereby providing a precise criterion for when its minimum distance strictly exceeds $d_0$.

\begin{theorem}\label{theorem-equa}
Let $\mathcal{C}(A)=[\mathcal{C}_{1},\ldots,\mathcal{C}_{N}]\cdot A$, where $A\in \mathbb{F}_{q}^{N\times M}$ is full-row-rank, and $\mathcal{C}_{i}$ is a $q$-ary linear code of length $n$ and minimum distance $d_i$ for $1\leq i\leq N$. Then, the minimum distance $d_{\mathcal{C}(A)}$ of the MP code $\mathcal{C}(A)$ satisfies $d_{\mathcal{C}(A)}=d_0$ if and only if at least one of the following conditions holds.
\begin{itemize}[nosep]
\item [(i)] $D_1(A)d_1=d_0$.
\item [(ii)] There exist an index $i_0\in P$, a minimum-weight codeword $\mathbf{c}=(c_1,\ldots,c_n)\in \mathcal{C}_{i_0}$, and a subset $S=\{(\lambda_{j,1},\ldots,\lambda_{j,i_0-1})\mid 1\leq j\leq n\}\subseteq T_{i_0}(A)$ such that
\begin{align}\label{eq-comp}
(\lambda_{1,k}c_1,\ldots,\lambda_{n,k}c_n)\in \mathcal{C}_{k} \ \mathrm{for \ all } \ 1\leq k\leq i_{0}-1.
\end{align}
\end{itemize}
\end{theorem}

\begin{proof}
If $D_1(A)d_1=d_0$, take a minimum-weight codeword $\mathbf{b}\in\mathcal{C}_1$. Then $[\mathbf{b},\mathbf{0},\ldots,\mathbf{0}]\cdot A$ has weight $\mathrm{wt}(A_1)d_1=D_1(A)d_1=d_0$, where $A_1$ is the first row of $A$. Thus, $d_{\mathcal{C}(A)}\leq d_0$. By Proposition \ref{proposition1}, we obtain $d_{\mathcal{C}(A)}=d_0$. We may therefore assume that $D_1(A)d_1>d_0$ and prove the equivalence with (ii).
We use the coordinate order in Eq. \eqref{eq-rowform} without changing the notation for codewords.

($\Longleftarrow$): Suppose there exist an index $i_0\in P$, a minimum-weight codeword $\mathbf{c}=(c_1,\ldots,c_n)\in \mathcal{C}_{i_0}$, and a subset $S=\{(\lambda_{j,1},\ldots,\lambda_{j,i_0-1})\mid 1\leq j\leq n\}\subseteq T_{i_0}(A)$ satisfying the condition \eqref{eq-comp}.
Denote
\begin{align*}
\mathbf{c}':=[\mathbf{c}^{(1)},\ldots,\mathbf{c}^{(i_{0}-1)}, \mathbf{c},\mathbf{0},\ldots,\mathbf{0}]\cdot A\in \mathcal{C}(A),
\end{align*}
where $\mathbf{c}^{(k)}:=(\lambda_{1,k}c_1,\ldots,\lambda_{n,k}c_n)\in \mathcal{C}_{k}$ for $1\leq k\leq i_0-1$. Let $A_j$ denote the $j$-th row of $A$.
Since $\mathbf{c}$ is a minimum-weight codeword of $\mathcal{C}_{i_0}$, without loss of generality, we can assume that $\mathbf{c}=(c_1,\ldots,c_{d_{i_0}},0,\ldots,0)$ with $c_i\neq 0$ for $1\leq i\leq d_{i_0}$. Hence, $\mathbf{c}'$ can be expressed as
\begin{align}\label{eq-con}
\mathbf{c}'=\left(c_1\left(\sum_{k=1}^{i_0-1}\lambda_{1,k}A_{k}+A_{i_0}\right),c_2\left(\sum_{k=1}^{i_0-1}\lambda_{2,k}A_{k}+A_{i_0}\right),
\ldots,c_{d_{i_0}}\left(\sum_{k=1}^{i_0-1}\lambda_{d_{i_0},k}A_{k}+A_{i_0}\right),
\mathbf{0},\ldots,\mathbf{0}\right).
\end{align}

It follows from Eq. \eqref{eq-mqqaain} that $\sum_{k=1}^{i_0-1}\lambda_{j,k}A_{k}+A_{i_0}$ is a minimum-weight codeword of $\mathcal{D}_{i_0}$, i.e., its Hamming weight is $D_{i_0}(A)$ for every $1\leq j\leq d_{i_0}$. Then, in terms of Eq. \eqref{eq-con}, we derive that the Hamming weight of $\mathbf{c}'$ is $D_{i_0}(A)d_{i_0}$. Since $i_0\in P$, we have $D_{i_0}(A)d_{i_0}=d_0$. Hence, the Hamming weight of $\mathbf{c}'$ is $d_{0}$, implying that $d_{\mathcal{C}(A)}\leq d_0$. Combining it with Proposition \ref{proposition1}, we derive $d_{\mathcal{C}(A)}=d_0$.

\vspace{6pt}

($\Longrightarrow$): Assume that $d_{\mathcal{C}(A)}=d_0$. Then, there exists a codeword $\mathbf{c}'\in \mathcal{C}(A)$ satisfying $\text{wt}(\mathbf{c}')=d_0$.
Since $\mathbf{c}'\in \mathcal{C}(A)$, we can find a codeword $\mathbf{c}^{(i)}:=(c_{1,i},\ldots,c_{n,i})\in\mathcal{C}_{i}$ for $1\leq i\leq N$ such that
\begin{align}\label{eq-rowrm}
\mathbf{c}'=\left(\sum_{i=1}^N c_{1,i}A_{i},\sum_{i=1}^N c_{2,i}A_{i},\ldots,\sum_{i=1}^N c_{n,i}A_{i}\right),
\end{align}
where $A_j$ denotes the $j$-th row of $A$.

Denote $S':=\{1\leq j\leq N\mid\mathbf{c}^{(j)}\neq\mathbf{0}\}$. Since $\mathbf{c}'\neq \mathbf{0}$, we have $S'\neq \emptyset$.
Let $i_0$ denote the maximal element of $S'$. Then, the codeword $\mathbf{c}'$ in Eq. \eqref{eq-rowrm} is transformed into
\begin{align}\label{eq-rowform-x1}
\mathbf{c}'=\left(\sum_{i=1}^{i_0} c_{1,i}A_{i},\sum_{i=1}^{i_0} c_{2,i}A_{i},\ldots,\sum_{i=1}^{i_0} c_{n,i}A_{i}\right).
\end{align}

Since $\mathbf{0}\neq\mathbf{c}^{(i_0)}=(c_{1,i_0},\ldots,c_{n,i_0})\in \mathcal{C}_{i_0}$, we have $\text{wt}(\mathbf{c}^{(i_0)})\geq d_{i_0}$.
Without loss of generality, we can assume that $c_{1,i_0},\ldots,c_{d_{i_0},i_0}$ are nonzero.
Noting that $\sum_{i=1}^{i_0} c_{1,i}A_{i}=\sum_{i=1}^{i_0-1} c_{1,i}A_{i}+c_{1,i_0}A_{i_0}$ and $c_{1,i_0}\neq 0$, it follows that $\sum_{i=1}^{i_0} c_{1,i}A_{i}\neq\mathbf{0}$.
As $\sum_{i=1}^{i_0} c_{1,i}A_{i}$ is a codeword of the code generated by the first $i_0$ rows of $A$, its Hamming weight is at least $D_{i_0}(A)$. Working on a similar discussion, we obtain
\begin{align}\label{e12}
\mathrm{wt}\left(\sum_{i=1}^{i_0} c_{j,i}A_{i}\right)\geq D_{i_0}(A) \text{ for all } 1\leq j\leq d_{i_0}.
\end{align}
It follows from Eq. \eqref{eq-rowform-x1} that
\begin{align*}
\mathrm{wt}(\mathbf{c}')\geq \sum_{j=1}^{d_{i_0}}\mathrm{wt}\left(\sum_{i=1}^{i_0} c_{j,i}A_{i}\right)\geq D_{i_0}(A)d_{i_0}.
\end{align*}

Since $D_1(A)d_1>d_0=\mathrm{wt}(\mathbf{c}')$, the preceding inequality excludes $i_0=1$. Moreover, $d_0\geq D_{i_0}(A)d_{i_0}\geq d_0$, so $i_0\in P$. Consequently,
\begin{align}\label{e13}
\mathrm{wt}(\mathbf{c}')\geq \sum_{j=1}^{d_{i_0}}\mathrm{wt}\left(\sum_{i=1}^{i_0} c_{j,i}A_{i}\right)\geq D_{i_0}(A)d_{i_0}=d_{0}.
\end{align}

Since $\text{wt}(\mathbf{c}')=d_0$, it follows from Eqs. \eqref{e12} and \eqref{e13} that
\begin{align}\label{eq-wt}
\mathrm{wt}\left(\sum_{i=1}^{i_0} c_{j,i}A_{i}\right)=D_{i_0}(A) \text{ for all } 1\leq j\leq d_{i_0}.
\end{align}
This implies that
\begin{align}\label{eqds}
c_{j,1}=\ldots=c_{j,i_{0}}=0\text{ for all } d_{i_0}+1\leq j\leq n.
\end{align}
Then, $\text{wt}(\mathbf{c}^{(i_0)})\leq d_{i_0}$, and hence $\text{wt}(\mathbf{c}^{(i_0)})=d_{i_0}$ since $\text{wt}(\mathbf{c}^{(i_0)})\geq d_{i_0}$. Therefore, $\mathbf{c}^{(i_0)}$ is a minimum-weight codeword of $\mathcal{C}_{i_0}$.

Let $S=\{(\lambda_{j,1},\ldots,\lambda_{j,i_{0}-1})\mid 1\leq j\leq n\}$, where
\begin{align}\label{eqq-miet}
(\lambda_{j,1},\ldots,\lambda_{j,i_0-1}) = \left\{
\begin{array}{cl}
\left(\frac{c_{j,1}}{c_{j,i_0}},\ldots, \frac{c_{j,i_0-1}}{c_{j,i_0}}\right), & \mathrm{if } \ 1\leq j\leq d_{i_0}, \\[1.5ex]
\left(\frac{c_{1,1}}{c_{1,i_0}},\ldots, \frac{c_{1,i_0-1}}{c_{1,i_0}}\right), & \mathrm{if } \ d_{i_0}+1\leq j\leq n.
\end{array} \right.
\end{align}
Combining Eqs. \eqref{eq-mqqaain} and \eqref{eq-wt}, we obtain $S\subseteq T_{i_0}(A)$.

We now check the condition in Eq. \eqref{eq-comp}. We derive, for all
$1\leq k\leq i_{0}-1$, that
\begin{align*}
(\lambda_{1,k}c_{1,i_{0}},\ldots,\lambda_{d_{i_0},k}c_{d_{i_0},i_0},0,\ldots,0)
&=(c_{1,k},\ldots,c_{d_{i_0},k},0,\ldots,0)\\
&=(c_{1,k},\ldots,c_{n,k})\\
&=\mathbf{c}^{(k)}\in\mathcal{C}_{k},
\end{align*}
where the first and second equalities follow from Eqs. \eqref{eqq-miet} and \eqref{eqds}, respectively.

Therefore, the index $i_0$, the codeword $\mathbf{c}^{(i_0)}$, and the set $S=\{(\lambda_{j,1},\ldots,\lambda_{j,i_0-1})\mid 1\leq j\leq n\}$ are respectively
the index $i_0$, the minimum-weight codeword $\mathbf{c}$, and the set $S$ that we want to seek in (ii). $\hfill\square$
\end{proof}

\begin{remark}
If $D_1(A)d_1>d_0$ and $d_{\mathcal C(A)}=d_0$, then Eq. \eqref{eq-wt} implies $T_{i_0}(A)\neq\emptyset$ for some $i_0\in P$. When $D_1(A)d_1=d_0$, equality holds even if $P=\emptyset$.
\end{remark}

By Theorem \ref{theorem-equa}, we obtain the following corollary.

\begin{corollary}\label{theorem-gener-bound1}
Let $A$ be an $N\times M$ matrix over $\mathbb{F}_q$ with rank $N$. Suppose that $P\neq\emptyset$ and let $j_0$ be the smallest element of $P$. Suppose $\mathcal{C}_{i}\supseteq \mathcal{C}_{j_0}$ for all $1\leq i\leq j_0-1$. Then, the minimum distance $d_{\mathcal{C}(A)}$ of $\mathcal{C}(A)$ is $d_{\mathcal{C}(A)}=d_0$.
\end{corollary}

\begin{proof}
If $D_1(A)d_1=d_0$, the conclusion follows from Theorem \ref{theorem-equa} (i). Assume now that $D_1(A)d_1>d_0$. Since $j_0$ is the smallest element of $P$, we obtain
\begin{align}\label{eq-compare1}
D_{j_0-1}(A)d_{j_0-1}>D_{j_0}(A)d_{j_0}.
\end{align}
Since $\mathcal{C}_{j_0-1}\supseteq \mathcal{C}_{j_0}$, we have $d_{j_0-1}\leq d_{j_0}$. Combining this with \eqref{eq-compare1}, we obtain $D_{j_0-1}(A)>D_{j_0}(A)$.

Take an arbitrary minimum-weight codeword $\mathbf{c}\in \mathcal{D}_{j_0}$. Set $\mathbf{c}=\sum_{i=1}^{j_0} \lambda_i A_i$.
If $\lambda_{j_0}=0$, then $\mathbf{c}=\sum_{i=1}^{j_0-1} \lambda_i A_i\in \mathcal{D}_{j_0-1}$. Since $\mathcal{D}_{j_0-1}$ has minimum distance $D_{j_0-1}(A)$, we obtain $\text{wt}(\mathbf{c})\geq D_{j_0-1}(A)$. Since we have shown that $D_{j_0-1}(A)>D_{j_0}(A)$, it follows that $\text{wt}(\mathbf{c})> D_{j_0}(A)$. This contradicts the assumption that $\text{wt}(\mathbf{c})=D_{j_0}(A)$. Hence, $\lambda_{j_0}\neq 0$. This implies that $\frac{1}{\lambda_{j_0}}\mathbf{c}=\sum_{i=1}^{j_0-1} \frac{\lambda_i}{\lambda_{j_0}} A_i +A_{j_0}$ is a minimum-weight codeword of $\mathcal{D}_{j_0}$.
By \eqref{eq-mqqaain}, $(\frac{\lambda_1}{\lambda_{j_0}},\ldots,\frac{\lambda_{j_0-1}}{\lambda_{j_0}})\in T_{j_0}(A)$. Therefore $T_{j_0}(A)\neq \emptyset$.

Choose a minimum-weight codeword $\mathbf{c}^{(j_0)}:=(c_1,\ldots,c_n)\in\mathcal{C}_{j_0}$ and fix an element $(\mu_1,\ldots,\mu_{j_0-1})\in T_{j_0}(A)$.
Define a set
\begin{align*}
S=\{(\lambda_{j,1},\ldots,\lambda_{j,j_0-1})\mid 1\leq j\leq n\} \text{ with } (\lambda_{j,1},\ldots,\lambda_{j,j_0-1}):=(\mu_1,\ldots,\mu_{j_0-1}) \text{ for all }1\leq j\leq n.
\end{align*}
Then, $S\subseteq T_{j_0}(A)$, and for all $1\leq k\leq j_0-1$ we derive
\begin{align*}
(\lambda_{1,k}c_1,\ldots,\lambda_{n,k}c_n)=(\mu_{k}c_1,\ldots,\mu_{k}c_n)=\mu_k\mathbf{c}^{(j_0)}\in \mathcal{C}_{j_0}\subseteq \mathcal{C}_{k}.
\end{align*}
By Theorem \ref{theorem-equa}, we obtain $d_{\mathcal{C}(A)}=d_0$, which completes the proof. $\hfill\square$
\end{proof}

\begin{remark}\label{remark-equcon}
If $P=\emptyset$, Theorem \ref{theorem-equa} (i) applies directly. For $P\neq \emptyset$, Corollary \ref{theorem-gener-bound1} applies when the constituent codes of $\mathcal{C}(A)$ are nested, i.e., $\mathcal{C}_1\supseteq\cdots\supseteq\mathcal{C}_N$. Together these results extend the result given in
\cite[Theorem 2.2]{Hernando2009Construction}.
\end{remark}

\section{Construction of QECCs from MP codes}\label{QECCsfromMP}

This section investigates the construction of QECCs from MP codes. Specifically, in Subsection \ref{QECCsexceed}, we develop a new method for constructing QECCs with minimum distances strictly greater than $d_0$. In Subsection \ref{QEexed}, we illustrate the construction with two examples and compare the parameters of the resulting codes with those in Grassl's database \cite{Grassl2024Bounds}.

\subsection{QECCs from MP codes with minimum distance exceeding \texorpdfstring{$d_0$}{d0}}\label{QECCsexceed}

In this subsection, let $A\in \mathbb{F}_{q^{2}}^{N\times N}$ be a $\tau$-OD matrix for some $\tau\in \text{Sym}_N$ and consider $M=N$ in Eqs. \eqref{d0} and \eqref{P}. Then, $d_0=\mathrm{min}\{(N-i+1)d_i\mid 1\leq i\leq N\}$ and $P=\{2\leq j\leq N \mid(N-j+1)d_j=d_0\}$. By using MP codes, we derive an approach of constructing QECCs with minimum distance exceeding $d_0$ in the following theorem.

\begin{theorem}\label{theorem-lift1}
Let $\mathcal{C}(A)=[\mathcal{C}_{1},\ldots,\mathcal{C}_{N}]\cdot A$, where $A\in \mathbb{F}_{q^{2}}^{N\times N}$ is a $\tau$-OD matrix for some
$\tau\in \text{Sym}_N$, and $\mathcal{C}_i$ is an $[n,k_i,d_i]_{q^2}$ linear code satisfying $\mathcal{C}_{\tau(i)}^{\perp_{\mathrm{H}}}\subseteq \mathcal{C}_{i}$
for all $1\leq i\leq N$. Assume $Nd_1>d_0$ and $P=\{j_0\}$. If, for any minimum-weight codeword $\mathbf{c}=(c_1,\ldots,c_n)\in \mathcal{C}_{j_0}$ and any subset
$S=\{(\lambda_{j,1},\ldots,\lambda_{j,j_0-1})\mid 1\leq j\leq n\}\subseteq T_{j_0}(A)$, there exists some $1\leq k\leq j_0-1$ such that
\begin{align}\label{qqqqecc}
(\lambda_{1,k}c_1,\ldots,\lambda_{n,k}c_n)\notin \mathcal{C}_{k},
\end{align}
then $\mathcal{C}(A)$ induces a QECC with parameters
\begin{align}\label{ineqqecc}
\bigg[\mspace{-4mu}\bigg[Nn, 2\sum_{i=1}^{N}k_i-Nn,\geq d_{0}+1\bigg]\mspace{-4mu}\bigg]_q.
\end{align}
\end{theorem}

\begin{proof}
As $A\in \mathbb{F}_{q^{2}}^{N\times N}$ is a $\tau$-OD matrix for some $\tau\in \text{Sym}_N$, there exists an invertible diagonal matrix $D\in\mathbb{F}_{q^{2}}^{N\times N}$ such that $AA^\dag=DP_\tau$. Then $(A^{-1})^{\dag}=(D^{-1})^{\dag}P_{\tau}A$. It follows from Proposition \ref{lemma2.4}
and the condition $\mathcal{C}_{\tau(i)}^{\perp_{\mathrm{H}}}\subseteq \mathcal{C}_{i}$ for all $1\leq i\leq N$ that
\begin{align*}
\mathcal{C}(A)^{\perp_{\mathrm{H}}}
=[\mathcal{C}_{1}^{\perp_{\mathrm{H}}},\ldots,\mathcal{C}_{N}^{\perp_{\mathrm{H}}}]\cdot (D^{-1})^{\dag}P_{\tau}A
=[\mathcal{C}_{\tau(1)}^{\perp_{\mathrm{H}}},\ldots,\mathcal{C}_{\tau(N)}^{\perp_{\mathrm{H}}}]\cdot A
\subseteq [\mathcal{C}_{1},\ldots,\mathcal{C}_{N}]\cdot A
=\mathcal{C}(A).
\end{align*}
Thus, $\mathcal{C}(A)$ is Hermitian dual-containing. Since $D_1(A)d_1=Nd_1>d_0$, condition (i) of Theorem \ref{theorem-equa} fails.
Moreover, since $P=\{j_0\}$ and, for any minimum-weight codeword $\mathbf{c}=(c_1,\ldots,c_n)\in \mathcal{C}_{j_0}$ and any subset $S=\{(\lambda_{j,1},\ldots,\lambda_{j,j_0-1})\mid 1\leq j\leq n\}\subseteq T_{j_0}(A)$, there exists some $1\leq k\leq j_0-1$ such that condition \eqref{qqqqecc} holds,
we know that condition (ii) of Theorem \ref{theorem-equa} fails as well. Therefore, $d_{\mathcal{C}(A)}\geq d_{0}+1$.
According to Proposition \ref{hermitian}, we derive that $\mathcal{C}(A)$ induces a QECC with parameters as shown in \eqref{ineqqecc}. $\hfill\square$
\end{proof}

\begin{corollary}\label{theorem-spec1}
Notation is as in Theorem~\ref{theorem-lift1}. Let $A=(a_{i,j})$ and $A^{-1}=(b_{i,j})$. Suppose one of the following cases holds.
\begin{itemize}[nosep]
\item [(1)] $P=\{2\}$ and, for any minimum-weight codeword $\mathbf{c}=(c_1,\ldots,c_n)\in \mathcal{C}_{2}$ and any subset
$S=\{\lambda_{j}\mid 1\leq j\leq n\}\subseteq \{-\frac{a_{2,j}}{a_{1,j}}\mid 1\leq j\leq N\}$, it holds that
\begin{align*}
(\lambda_{1}c_1,\ldots,\lambda_{n}c_n)\notin \mathcal{C}_{1};
\end{align*}

\item [(2)] $P=\{N\}$ and, for any minimum-weight codeword $\mathbf{c}=(c_1,\ldots,c_n)\in \mathcal{C}_{N}$ and any subset
$S=\{(\lambda_{j,1},\ldots,\lambda_{j,N-1})\mid 1\leq j\leq n\}\subseteq \{(\frac{b_{i,1}}{b_{i,N}},\ldots,\frac{b_{i,N-1}}{b_{i,N}})\mid 1\leq i\leq N\}$,
there exists some $1\leq k\leq N-1$ such that
\begin{align*}
(\lambda_{1,k}c_1,\ldots,\lambda_{n,k}c_n)\notin \mathcal{C}_{k}.
\end{align*}
\end{itemize}

Then, $\mathcal{C}(A)$ induces a QECC with parameters as presented in Eq. \eqref{ineqqecc}.
\end{corollary}

\begin{proof}
The result holds true for case (1) since $T_{2}(A)=\{-\frac{a_{2,j}}{a_{1,j}}\mid 1\leq j\leq N\}$.
The result holds true for case (2) follows from the fact that $A^{-1}A=I_N$, i.e., $\sum_{j=1}^N b_{i,j}A_j=\mathbf{e}_i$ for every $1\leq i\leq N$, which implies that $T_{N}(A)=\{(\frac{b_{i,1}}{b_{i,N}},\ldots,\frac{b_{i,N-1}}{b_{i,N}})\mid 1\leq i\leq N\}$. $\hfill\square$
\end{proof}

Based on Corollary \ref{theorem-spec1}, we design Algorithm \ref{algor} for constructing record-breaking QECCs from MP codes.

\begin{algorithm}[!htb]
\caption{Constructing Record-Breaking QECCs via Corollary \ref{theorem-spec1}}
\label{algor}
\small
\begin{algorithmic}[1]

\Require An $N\times N$ $\tau$-OD matrix $A=(a_{i,j})$ over $\mathbb F_{q^2}$ and linear $[n,k_i,d_i]_{q^2}$ codes $\mathcal C_i$ with parity-check matrices $H_i$ such that $\mathcal C_{\tau(i)}^{\perp_{\mathrm H}} \subseteq\mathcal C_i$ for $1\leq i\leq N$. Assume that $d_0=\mathrm{min}\{(N-i+1)d_i\mid 1\leq i\leq N\}$
is attained only at $i=j_0\in\{2,N\}$.

\Ensure A record-breaking $[[Nn,K,d_{\mathcal Q}]]_q$ QECC if the test in Corollary \ref{theorem-spec1} passes and $d_{\mathcal Q}>d_{\mathrm L}$.

\State $K\gets 2\sum_{i=1}^{N}k_i-Nn$.

\State Let $d_{\mathrm L}$ be the best-known lower bound on the minimum distance of $[[Nn,K]]_q$ QECCs in Grassl's database \cite{Grassl2024Bounds}.

\State For any matrix $M$, let $M_I$ denote the submatrix formed by the columns of $M$ indexed by $I$ in increasing order. In particular, $H_{k,I}=(H_k)_I$.

\State If $j_0=2$, set $T_2(A)\gets
\left\{-\frac{a_{2,j}}{a_{1,j}}
\,\middle|\,1\leq j\leq N\right\}$,
identifying each scalar with a one-tuple.

\State If $j_0=N>2$, write $A^{-1}=(b_{i,j})$ and set
$T_N(A)\gets
\left\{\left(\frac{b_{i,1}}{b_{i,N}},\ldots,
\frac{b_{i,N-1}}{b_{i,N}}\right)
\,\middle|\,1\leq i\leq N\right\}$.

\For{each $I\subseteq\{1,\ldots,n\}$ with $|I|=d_{j_0}$ and
$\operatorname{rank}(H_{j_0,I})=d_{j_0}-1$}

    \State Find the unique $\mathbf c_I=(c_j)_{j\in I}$ such that $H_{j_0,I}\mathbf c_I^\top=\mathbf 0$ and $c_{\min I}=1$.

    \For{each assignment of a tuple $(\lambda_{j,1},\ldots,\lambda_{j,j_0-1})\in T_{j_0}(A)$ to each $j\in I$, allowing repetitions}

        \If{$H_{k,I}(\lambda_{j,k}c_j)_{j\in I}^\top=\mathbf 0$ for all $1\leq k<j_0$}
            \State \textbf{stop}
        \EndIf

    \EndFor
\EndFor

\State Construct $\mathcal Q$ from $\mathcal C(A)$ via Corollary \ref{theorem-spec1}.

\State Let $G$ and $H$ be a generator matrix and a parity-check matrix of $\mathcal C(A)$, respectively.

\For{$t=d_0+1,\ldots,\frac{Nn-K}{2}+1$}

    \If{some $J\subseteq\{1,\ldots,Nn\}$ of size $t$ satisfies
    $\displaystyle
    \operatorname{rank}(H_J)<
    \begin{cases}
        \operatorname{rank}(G_J), & K>0,\\
        t, & K=0
    \end{cases}$}

        \If{$t\leq d_{\mathrm L}$}
            \State \textbf{stop}
        \EndIf

        \State \Return $\mathcal Q$ as a record-breaking
        $[[Nn,K,t]]_q$ QECC.

    \EndIf
\EndFor

\end{algorithmic}
\end{algorithm}

\subsection{Record-breaking QECCs with minimum distance exceeding \texorpdfstring{$d_0$}{d0}}\label{QEexed}
Corollary \ref{theorem-spec1} and Algorithm \ref{algor} are particularly useful for the explicit construction of QECCs whose minimum distances exceed both $d_0$ and those of the corresponding best-known QECCs in Grassl's database \cite{Grassl2024Bounds}. To illustrate this, we first present two examples.

\begin{example}{\rm (Record-breaking $[[16,4,6]]_4$ QECC).}\label{quaternary}
Take $q=4$, $N=2$, and $n=8$ in Corollary \ref{theorem-spec1} (1). Let $u$ be a primitive element of $\mathbb{F}_{16}=\mathbb{F}_2[u]$ satisfying $u^4=u+1$.
Set $\mathbf{a}=(1,u,u^2,u^3,u^4,u^5,u^{13},u^{10})$ and $\mathbf{v}=(1,u^2,1,u^{14},u^6,u^6,u^{14},u^2)$. Consider the GRS codes
\[
\mathcal{C}_1=\operatorname{GRS}_6(\mathbf{a},\mathbf{1}), \ \mathcal{C}_2=\operatorname{GRS}_4(\mathbf{a}^4,\mathbf{v})
\]
with parameters $[8,6,3]_{16}$ and $[8,4,5]_{16}$, respectively, where $\mathbf{1}$ denotes the all-ones vector of length $8$.
Then $\mathcal{C}_2^{\perp_{\mathrm H}}=\operatorname{GRS}_4(\mathbf{a},\mathbf{1})\subseteq\mathcal{C}_1$.
Equivalently, $\mathcal{C}_1^{\perp_{\mathrm H}}\subseteq\mathcal{C}_2$.

Define the $4^{2}$-ary MP code $\mathcal{C}(A):=[\mathcal{C}_1,\mathcal{C}_2]\cdot A$, where $A=(a_{i,j})$ with $a_{1,1}=a_{2,1}=1$, $a_{1,2}=u^3$ and $a_{2,2}=u^6$. Then $A$ is NSC. Moreover, a direct calculation gives $AA^\dagger=\operatorname{diag}(u^{11},u^{14})P_\tau$ with $\tau=(1,2)$.
Thus, $A$ is a $(1,2)$-OD matrix. It follows that
$\mathcal{C}(A)^{\perp_{\mathrm H}}=[\mathcal{C}_2^{\perp_{\mathrm H}},\mathcal{C}_1^{\perp_{\mathrm H}}]\cdot A\subseteq[\mathcal{C}_1,\mathcal{C}_2]\cdot A
=\mathcal{C}(A)$.

As $d_1=3$ and $d_2=5$, we have $d_0=\min\{2d_1,d_2\}=5$ and $P=\{2\}$. As $\mathbb{F}_{16}$ has characteristic two, we obtain
$T_2(A)=\left\{-\frac{a_{2,1}}{a_{1,1}},-\frac{a_{2,2}}{a_{1,2}}\right\}=\{-1,-u^3\}=\{1,u^3\}$ and the set $S=\{\lambda_j\mid 1\leq j\leq 8\}$ is one of
$\{1\}$, $\{u^3\}$, and $\{1,u^3\}$. Let $I_1,\ldots,I_{56}$ denote all $\binom{8}{5}=56$ subsets of $\{1,\ldots,8\}$ of cardinality $5$. For $1\leq i\leq 56$, define
\[
\mathcal{M}_{I_i}
=\left\{\mathbf{c}\in\mathcal{C}_2\ \middle|\
\operatorname{wt}(\mathbf{c})=d_2=5,\
\operatorname{supp}(\mathbf{c})=I_i\right\}.
\]
Then $|\mathcal{M}_{I_i}|=|\mathbb{F}_{16}^{*}|=15$. Consequently, the set $\mathcal{N}:=\bigcup_{i=1}^{56}\mathcal{M}_{I_i}$ of all minimum-weight codewords of the GRS code $\mathcal{C}_2$ has cardinality $56\cdot 15=840$.

A parity-check matrix of $\mathcal{C}_1$ is
\[
H_1=\begin{pmatrix}
u^{12} & u^5 & u^{12} & u^8 & u^6 & u^6 & u^8 & u^5\\
u^{12} & u^6 & u^{14} & u^{11} & u^{10} & u^{11} & u^6 & 1
\end{pmatrix}.
\]
An exhaustive check using Algorithm \ref{algor} confirms that $H_1(\lambda_1c_1,\ldots,\lambda_8c_8)^{\top}\ne\mathbf{0}$ for every $\mathbf{c}=(c_1,\ldots,c_8)\in\mathcal{N}$ and every $S=\{\lambda_j\mid 1\leq j\leq 8\}\subseteq T_2(A)$. Equivalently,
$(\lambda_1c_1,\ldots,\lambda_8c_8)\notin\mathcal{C}_1$ for all such choices.
Hence, by Corollary \ref{theorem-spec1} (1), $\mathcal{C}(A)$ induces a QECC $\mathcal{Q}$ with parameters $[[16,4,d_{\mathcal{Q}}\geq 6]]_4$.

To determine the exact value of $d_{\mathcal{Q}}$, let $\mathbf{x}$ be any minimum-weight codeword of $\mathcal{C}_1$.
Then
\[
\mathbf{w}:=[\mathbf{x},\mathbf{0}]\cdot A
=(\mathbf{x},u^3\mathbf{x})\in\mathcal{C}(A)
\]
has weight $2\operatorname{wt}(\mathbf{x})=6$. Thus, $d_{\mathcal{C}(A)}\leq 6$. On the other hand, Theorem \ref{theorem-equa} yields $d_{\mathcal{C}(A)}>d_0=5$.
Therefore, $d_{\mathcal{C}(A)}=6$. As $\mathcal{C}(A)^{\perp_{\mathrm H}}=[\mathcal{C}_2^{\perp_{\mathrm H}},\mathcal{C}_1^{\perp_{\mathrm H}}]\cdot A$, we have
\begin{align*}
d_{\mathcal{C}(A)^{\perp_{\mathrm H}}}\geq \min\left\{2d\bigl(\mathcal{C}_2^{\perp_{\mathrm H}}\bigr),d\bigl(\mathcal{C}_1^{\perp_{\mathrm H}}\bigr)\right\}
=\min\{10,7\}=7>6=d_{\mathcal{C}(A)}.
\end{align*}
By Proposition \ref{hermitian}, we have $d_{\mathcal{Q}}=\operatorname{wt}\bigl(\mathcal{C}(A)\setminus\mathcal{C}(A)^{\perp_{\mathrm H}}\bigr)
=d_{\mathcal{C}(A)}=6$. Therefore, $\mathcal{Q}$ is a pure $[[16,4,6]]_4$ QECC. Its minimum distance improves that of the best-known $[[16,4,5]]_4$ QECC listed in Grassl's database \cite{Grassl2024Bounds}.
\end{example}

\begin{example}{\rm (Record-breaking $[[21,7,7]]_7$ QECC).}\label{septenary}
Take $q=7$, $N=3$, and $n=7$ in Corollary~\ref{theorem-spec1} (2). Let $u$ be a primitive element of $\mathbb F_{49}=\mathbb F_7[u]$ satisfying $u^2=u+4$.
Set $\mathbf a=(0,1,2,3,4,5,6)$, $\mathbf b=(0,1,2,3,4,5,u)$, $\mathbf h=(1,1,3,u^{26},u^{17},u^{14},u^{45})$, and
$\mathbf v=(u^{47},u^{33},u^{37},u^4,u^{35},u^{20},u^{28})$. Consider the GRS codes
\[
\mathcal C_1=\operatorname{GRS}_5(\mathbf a,\mathbf 1),
\quad
\mathcal C_2=\operatorname{GRS}_5(\mathbf b,\mathbf v),
\quad
\mathcal C_3=\operatorname{GRS}_4(\mathbf b^7,\mathbf h^7)
\]
with parameters $[7,5,3]_{49}$, $[7,5,3]_{49}$, and $[7,4,4]_{49}$, respectively. It is verified that
$\mathcal C_1^{\perp_{\mathrm H}}=\operatorname{GRS}_2(\mathbf a,\mathbf 1)\subseteq\mathcal C_1$,
$\mathcal C_2^{\perp_{\mathrm H}}=\operatorname{GRS}_2(\mathbf b^7,\mathbf h^7)\subseteq\mathcal C_3$, and
$\mathcal C_3^{\perp_{\mathrm H}}=\operatorname{GRS}_3(\mathbf b,\mathbf v)\subseteq\mathcal C_2$.

Define the $7^{2}$-ary MP code $\mathcal C(A):=[\mathcal C_1,\mathcal C_2,\mathcal C_3]\cdot A$, where
\[
 A=\begin{pmatrix}1&1&1\\1&2&4\\1&4&2\end{pmatrix},
 \qquad
 B=A^{-1}=(b_{i,j})=\begin{pmatrix}5&5&5\\5&6&3\\5&3&6\end{pmatrix}.
\]
Then $A$ is NSC. Moreover, $AA^\dagger=3P_\tau$ with $\tau=(2,3)$. Hence, $A$ is a $(2,3)$-OD matrix and
\[
 \mathcal C(A)^{\perp_{\mathrm H}}
 =[\mathcal C_1^{\perp_{\mathrm H}},
   \mathcal C_3^{\perp_{\mathrm H}},
   \mathcal C_2^{\perp_{\mathrm H}}]\cdot A
 \subseteq\mathcal C(A).
\]

Since $d_1=d_2=3$ and $d_3=4$, we have $d_0=\min\{3d_1,2d_2,d_3\}=4$ and $P=\{3\}=\{N\}$. Note that $T_3(A)=\left\{\left(\frac{b_{i,1}}{b_{i,3}},\frac{b_{i,2}}{b_{i,3}}\right)\,\middle|\,1\leq i\leq 3\right\}=\{(1,1),(4,2),(2,4)\}$.
Thus, the set $S=\{(\lambda_{j,1},\lambda_{j,2})\mid 1\leq j\leq 7\}$ can be any of the seven nonempty subsets of $T_3(A)$.
Let $I_1,\ldots,I_{35}$ denote all $\binom{7}{4}=35$ subsets of $\{1,\ldots,7\}$ of cardinality $4$. For $1\leq i\leq 35$, define
\[
\mathcal{M}_{I_i}
=\left\{\mathbf{c}\in\mathcal{C}_3\ \middle|\
\operatorname{wt}(\mathbf{c})=d_3=4,\
\operatorname{supp}(\mathbf{c})=I_i\right\}.
\]
Then $|\mathcal{M}_{I_i}|=|\mathbb{F}_{49}^{*}|=48$. Consequently, the set $\mathcal{N}:=\bigcup_{i=1}^{35}\mathcal{M}_{I_i}$ of all minimum-weight codewords of the GRS code $\mathcal{C}_3$ has cardinality $35\cdot 48=1{,}680$.

Parity-check matrices of $\mathcal{C}_1$ and $\mathcal{C}_2$ are given by
\[
H_1=\begin{pmatrix}
1&1&1&1&1&1&1\\
0&1&2&3&4&5&6
\end{pmatrix},
\qquad
H_2=\begin{pmatrix}
1&1&3&u^{26}&u^{17}&u^{14}&u^{45}\\
0&1&6&u^{34}&u&u^6&u^{46}
\end{pmatrix}.
\]
An exhaustive check using Algorithm~\ref{algor} confirms that for every $\mathbf{c}=(c_1,\ldots,c_7)\in\mathcal{N}$ and every choice of
$(\lambda_{j,1},\lambda_{j,2})\in T_3(A)$ for $1\leq j\leq 7$, there exists some $k\in\{1,2\}$ such that $H_k(\lambda_{1,k}c_1,\ldots,\lambda_{7,k}c_7)^\top\ne\mathbf{0}$. Equivalently, for all such choices, we have $(\lambda_{1,1}c_1,\ldots,\lambda_{7,1}c_7)\notin\mathcal{C}_1$ or $(\lambda_{1,2}c_1,\ldots,\lambda_{7,2}c_7)\notin\mathcal{C}_2$.
Hence, by Corollary \ref{theorem-spec1} (2), $\mathcal{C}(A)$ induces a QECC $\mathcal{Q}$ with parameters $[[21,7,d_{\mathcal{Q}}\geq 5]]_7$.

To determine the exact value of $d_{\mathcal{Q}}$, let $\mathbf{x}=(-1,2,-1,0,0,0,0)\in\mathcal{C}_1$ and $\mathbf{y}=(1,-2,5,0,0,0,0)\in\mathcal{C}_2$. Then
\[
\mathbf{w}:=[\mathbf{x},\mathbf{y},\mathbf{0}]\cdot A
=(\mathbf{x}+\mathbf{y},\mathbf{x}+2\mathbf{y},
  \mathbf{x}+4\mathbf{y})\in\mathcal{C}(A)
\]
has weight $1+3+3=7$. Thus, $d_{\mathcal{C}(A)}\leq 7$. On the other hand, a parity-check matrix of $\mathcal{C}(A)$ is
\[
H=\begin{pmatrix}
H_1&H_1&H_1\\
H_2&4H_2&2H_2\\
H_3&2H_3&4H_3
\end{pmatrix},
\ \ \text{where}\
H_3=\bigl(v_j^7(b_j^7)^r\bigr)_{0\leq r\leq 2,\,1\leq j\leq 7}.
\]
Since any $6$ columns of $H$ are linearly independent, we have $d_{\mathcal{C}(A)}\geq 7$ and hence $d_{\mathcal{C}(A)}=7$.
Moreover, any $7$ columns of a generator matrix $G=(g_{i,j})$ of $\mathcal{C}(A)$ are linearly independent. As the Frobenius automorphism $x\mapsto x^7$ preserves rank and $(g_{i,j}^7)$ is a parity-check matrix of $\mathcal{C}(A)^{\perp_{\mathrm H}}$, we have
$d_{\mathcal{C}(A)^{\perp_{\mathrm H}}}\geq 8>7=d_{\mathcal{C}(A)}$. By Proposition~\ref{hermitian}, we have $d_{\mathcal{Q}}=\operatorname{wt}\bigl(\mathcal{C}(A)\setminus\mathcal{C}(A)^{\perp_{\mathrm H}}\bigr)=d_{\mathcal{C}(A)}=7$. Therefore, $\mathcal{Q}$ is a pure $[[21,7,7]]_7$ QECC. Its minimum distance improves that of the best-known $[[21,7,6]]_7$ QECC listed in Grassl's database \cite{Grassl2024Bounds}.
\end{example}

\begin{remark}
Following the approach illustrated in Examples \ref{quaternary} and \ref{septenary}, we employ Algorithm \ref{algor} to construct the $132$ new QECCs listed in
Table \ref{tab:mp-132}. For each of these QECCs, the minimum distance $d_{\mathcal Q}$ satisfies
\[
d_{\mathcal Q}>\max\{d_0,d_{\mathrm L}\},
\]
where $d_0=\min\{(N-i+1)d_i\mid 1\leq i\leq N\}$ and $d_{\mathrm L}$ denotes the lower bound on the largest possible minimum distance of QECCs with the same alphabet size, length, and dimension, as listed in Grassl's database \cite{Grassl2024Bounds}. Thus, all $132$ QECCs improve the corresponding best-known records in \cite{Grassl2024Bounds}.

Specifically, $d_{\mathcal Q}$ exceeds $d_0$ by one, two, three, and four in $121$, $7$, $3$, and $1$ cases, respectively. Moreover, $d_{\mathcal Q}$ exceeds $d_{\mathrm L}$ by one, two, and three in $107$, $24$, and $1$ cases, respectively. In particular, the QECC with parameters $[[46,0,19]]_8$ (No.~$62$) achieves the largest improvements over both $d_0$ and $d_{\mathrm L}$, namely,
\[
d_{\mathcal Q}-d_0=19-15=4,
\qquad
d_{\mathcal Q}-d_{\mathrm L}=19-16=3.
\]
Explicit constructions of the MP codes corresponding to these $132$ QECCs, including their constituent codes, defining matrices, and generator matrices, are available at \url{https://github.com/mengcaomath-cloud/MP-Codes-and-QECCs/blob/main/MP-codes-132-QECCs.pdf}.
\end{remark}

\begin{table}[p]
\centering
\linespread{1}\selectfont
\caption{Comparison of $132$ $q$-ary QECCs constructed via Algorithm \ref{algor} with Grassl's bounds \cite{Grassl2024Bounds}.}
\label{tab:mp-132}
\vspace{6pt}
\begingroup
\fontsize{7.5}{8.65}\selectfont
\setlength{\tabcolsep}{1.55pt}
\setlength{\arrayrulewidth}{0.5pt}
\renewcommand{\arraystretch}{1.046}
\begin{tabular*}{\linewidth}{@{\extracolsep{\fill}}rccccccc|
rccccccc@{}}
\noalign{\hrule height 0.75pt}
\rule[-5.7pt]{0pt}{15.1pt}No. & $q$ & $N$ & $\tau$ & QECC & $d_0$
& $[d_{\mathrm L},d_{\mathrm U}]$ & $d_{\mathcal{Q}}-d_{\mathrm L}$
& No. & $q$ & $N$ & $\tau$ & QECC & $d_0$
& $[d_{\mathrm L},d_{\mathrm U}]$ & $d_{\mathcal{Q}}-d_{\mathrm L}$\\
\hline
\rule{0pt}{9.4pt}1 & 4 & 2 & $(1,2)$ & $[[18,6,6]]_{4}^{\star}$ & 5 & $[5,7]$ & $1$
& 67 & 8 & 2 & $(1,2)$ & $[[48,6,16]]_{8}^{\star}$ & 13 & $[15,22]$ & $1$\\
2 & 4 & 2 & $(1,2)$ & $[[20,10,5]]_{4}^{\star}$ & 4 & $[4,6]$ & $1$
& 68 & 8 & 2 & $(1,2)$ & $[[50,22,11]]_{8}^{\star}$ & 10 & $[10,15]$ & $1$\\
3 & 4 & 2 & $(1,2)$ & $[[22,6,7]]_{4}^{\star}$ & 6 & $[6,9]$ & $1$
& 69 & 8 & 2 & $(1,2)$ & $[[50,16,13]]_{8}^{\star}$ & 11 & $[12,18]$ & $1$\\
4 & 4 & 2 & $(1,2)$ & $[[22,4,8]]_{4}^{\star}$ & 7 & $[7,10]$ & $1$
& 70 & 8 & 2 & $(1,2)$ & $[[50,14,14]]_{8}^{\star}$ & 13 & $[13,19]$ & $1$\\
5 & 4 & 2 & $(1,2)$ & $[[24,6,8]]_{4}^{\star}$ & 7 & $[7,10]$ & $1$
& 71 & 8 & 2 & $(1,2)$ & $[[50,10,15]]_{8}^{\star}$ & 13 & $[14,21]$ & $1$\\
6 & 4 & 2 & $(1,2)$ & $[[28,4,10]]_{4}^{\star}$ & 9 & $[9,12]$ & $1$
& 72 & 8 & 2 & $(1,2)$ & $[[50,8,16]]_{8}^{\star}$ & 14 & $[15,22]$ & $1$\\
7 & 4 & 2 & $(1,2)$ & $[[32,2,12]]_{4}^{\star}$ & 11 & $[11,15]$ & $1$
& 73 & 8 & 2 & $(1,2)$ & $[[50,2,18]]_{8}^{\star}$ & 17 & $[17,25]$ & $1$\\
8 & 4 & 4 & $(1,2)(3,4)$ & $[[56,32,8]]_{4}^{\diamond}$ & 7 & $[7,12]$ & $1$
& 74 & 8 & 2 & $(1,2)$ & $[[52,18,13]]_{8}^{\star}$ & 12 & $[12,18]$ & $1$\\
9 & 5 & 2 & $(1,2)$ & $[[30,14,7]]_{5}^{\star}$ & 6 & $[6,9]$ & $1$
& 75 & 8 & 2 & $(1,2)$ & $[[52,16,14]]_{8}^{\star}$ & 13 & $[12,19]$ & $2$\\
10 & 5 & 2 & $(1,2)$ & $[[30,6,10]]_{5}^{\star}$ & 7 & $[9,13]$ & $1$
& 76 & 8 & 2 & $(1,2)$ & $[[52,10,16]]_{8}^{\star}$ & 15 & $[15,22]$ & $1$\\
11 & 5 & 2 & $(1,2)$ & $[[32,10,9]]_{5}^{\star}$ & 7 & $[8,12]$ & $1$
& 77 & 8 & 2 & $(1,2)$ & $[[52,6,17]]_{8}^{\star}$ & 16 & $[16,24]$ & $1$\\
12 & 5 & 2 & $(1,2)$ & $[[34,12,9]]_{5}^{\star}$ & 8 & $[8,12]$ & $1$
& 78 & 8 & 2 & $(1,2)$ & $[[52,4,18]]_{8}^{\star}$ & 17 & $[17,25]$ & $1$\\
13 & 5 & 2 & $(1,2)$ & $[[36,14,9]]_{5}^{\star}$ & 8 & $[8,11]$ & $1$
& 79 & 8 & 2 & $(1,2)$ & $[[54,24,12]]_{8}^{\star}$ & 11 & $[10,16]$ & $2$\\
14 & 5 & 2 & $(1,2)$ & $[[36,8,11]]_{5}^{\star}$ & 10 & $[10,15]$ & $1$
& 80 & 8 & 2 & $(1,2)$ & $[[54,18,14]]_{8}^{\star}$ & 13 & $[12,19]$ & $2$\\
15 & 5 & 2 & $(1,2)$ & $[[38,10,11]]_{5}^{\star}$ & 10 & $[10,15]$ & $1$
& 81 & 8 & 2 & $(1,2)$ & $[[54,12,16]]_{8}^{\star}$ & 15 & $[15,22]$ & $1$\\
16 & 5 & 2 & $(1,2)$ & $[[38,8,12]]_{5}^{\star}$ & 11 & $[11,16]$ & $1$
& 82 & 8 & 2 & $(1,2)$ & $[[54,8,17]]_{8}^{\star}$ & 16 & $[16,24]$ & $1$\\
17 & 5 & 2 & $(1,2)$ & $[[38,4,13]]_{5}^{\star}$ & 12 & $[12,18]$ & $1$
& 83 & 8 & 2 & $(1,2)$ & $[[54,6,18]]_{8}^{\star}$ & 17 & $[17,25]$ & $1$\\
18 & 5 & 2 & $(1,2)$ & $[[40,12,11]]_{5}^{\star}$ & 10 & $[10,14]$ & $1$
& 84 & 8 & 2 & $(1,2)$ & $[[56,22,13]]_{8}^{\star}$ & 12 & $[11,18]$ & $2$\\
19 & 5 & 2 & $(1,2)$ & $[[42,8,13]]_{5}^{\star}$ & 12 & $[12,17]$ & $1$
& 85 & 8 & 2 & $(1,2)$ & $[[56,20,14]]_{8}^{\star}$ & 13 & $[12,19]$ & $2$\\
20 & 5 & 2 & $(1,2)$ & $[[42,6,14]]_{5}^{\star}$ & 13 & $[13,19]$ & $1$
& 86 & 8 & 2 & $(1,2)$ & $[[56,16,15]]_{8}^{\star}$ & 14 & $[14,21]$ & $1$\\
21 & 5 & 2 & $(1,2)$ & $[[44,10,13]]_{5}^{\star}$ & 12 & $[12,17]$ & $1$
& 87 & 8 & 2 & $(1,2)$ & $[[56,14,16]]_{8}^{\star}$ & 15 & $[15,22]$ & $1$\\
22 & 5 & 2 & $(1,2)$ & $[[44,4,15]]_{5}^{\star}$ & 14 & $[14,21]$ & $1$
& 88 & 8 & 2 & $(1,2)$ & $[[56,10,17]]_{8}^{\star}$ & 16 & $[16,24]$ & $1$\\
23 & 5 & 2 & $(1,2)$ & $[[46,6,15]]_{5}^{\star}$ & 14 & $[13,20]$ & $2$
& 89 & 8 & 2 & $(1,2)$ & $[[56,8,18]]_{8}^{\star}$ & 17 & $[17,25]$ & $1$\\
24 & 5 & 2 & $(1,2)$ & $[[46,4,16]]_{5}^{\star}$ & 15 & $[14,21]$ & $2$
& 90 & 8 & 2 & $(1,2)$ & $[[56,2,20]]_{8}^{\star}$ & 19 & $[19,28]$ & $1$\\
25 & 5 & 2 & $(1,2)$ & $[[48,8,15]]_{5}^{\star}$ & 14 & $[14,20]$ & $1$
& 91 & 8 & 2 & $(1,2)$ & $[[58,24,13]]_{8}^{\star}$ & 12 & $[11,18]$ & $2$\\
26 & 5 & 2 & $(1,2)$ & $[[48,2,17]]_{5}^{\star}$ & 16 & $[16,23]$ & $1$
& 92 & 8 & 2 & $(1,2)$ & $[[58,22,14]]_{8}^{\star}$ & 13 & $[12,19]$ & $2$\\
27 & 5 & 2 & $(1,2)$ & $[[48,0,18]]_{5}^{\star}$ & 17 & $[16,25]$ & $2$
& 93 & 8 & 2 & $(1,2)$ & $[[58,18,15]]_{8}^{\star}$ & 14 & $[14,21]$ & $1$\\
28 & 5 & 2 & $(1,2)$ & $[[50,4,17]]_{5}^{\star}$ & 16 & $[15,23]$ & $2$
& 94 & 8 & 2 & $(1,2)$ & $[[58,16,16]]_{8}^{\star}$ & 15 & $[14,22]$ & $2$\\
29 & 5 & 3 & $(2,3)$ & $[[60,24,12]]_{5}^{\diamond}$ & 11 & $[11,18]$ & $1$
& 95 & 8 & 2 & $(1,2)$ & $[[58,12,17]]_{8}^{\star}$ & 16 & $[16,24]$ & $1$\\
30 & 5 & 3 & $(2,3)$ & $[[69,39,10]]_{5}^{\diamond}$ & 9 & $[9,15]$ & $1$
& 96 & 8 & 2 & $(1,2)$ & $[[58,10,18]]_{8}^{\star}$ & 17 & $[17,25]$ & $1$\\
31 & 5 & 3 & $(2,3)$ & $[[69,33,12]]_{5}^{\diamond}$ & 11 & $[11,18]$ & $1$
& 97 & 8 & 2 & $(1,2)$ & $[[58,6,19]]_{8}^{\star}$ & 18 & $[18,27]$ & $1$\\
32 & 5 & 3 & $(2,3)$ & $[[72,38,11]]_{5}^{\diamond}$ & 10 & $[10,17]$ & $1$
& 98 & 8 & 2 & $(1,2)$ & $[[58,4,20]]_{8}^{\star}$ & 19 & $[19,28]$ & $1$\\
33 & 5 & 3 & $(2,3)$ & $[[72,36,12]]_{5}^{\diamond}$ & 11 & $[11,18]$ & $1$
& 99 & 8 & 2 & $(1,2)$ & $[[60,26,13]]_{8}^{\star}$ & 12 & $[11,18]$ & $2$\\
34 & 5 & 4 & $(1,2)(3,4)$ & $[[84,62,7]]_{5}^{\diamond}$ & 6 & $[6,11]$ & $1$
& 100 & 8 & 2 & $(1,2)$ & $[[60,24,14]]_{8}^{\star}$ & 13 & $[12,19]$ & $2$\\
35 & 5 & 4 & $(1,2)(3,4)$ & $[[92,70,7]]_{5}^{\diamond}$ & 6 & $[6,11]$ & $1$
& 101 & 8 & 2 & $(1,2)$ & $[[60,20,15]]_{8}^{\star}$ & 14 & $[14,21]$ & $1$\\
36 & 5 & 4 & $(1,2)(3,4)$ & $[[96,74,7]]_{5}^{\diamond}$ & 6 & $[6,11]$ & $1$
& 102 & 8 & 2 & $(1,2)$ & $[[60,18,16]]_{8}^{\star}$ & 15 & $[14,22]$ & $2$\\
37 & 7 & 2 & $(1,2)$ & $[[44,10,13]]_{7}^{\star}$ & 11 & $[12,18]$ & $1$
& 103 & 8 & 2 & $(1,2)$ & $[[60,14,17]]_{8}^{\star}$ & 16 & $[16,24]$ & $1$\\
38 & 7 & 2 & $(1,2)$ & $[[44,8,14]]_{7}^{\star}$ & 13 & $[13,19]$ & $1$
& 104 & 8 & 2 & $(1,2)$ & $[[60,12,18]]_{8}^{\star}$ & 17 & $[17,25]$ & $1$\\
39 & 7 & 2 & $(1,2)$ & $[[46,18,11]]_{7}^{\star}$ & 10 & $[10,15]$ & $1$
& 105 & 8 & 2 & $(1,2)$ & $[[60,8,19]]_{8}^{\star}$ & 18 & $[18,27]$ & $1$\\
40 & 7 & 2 & $(1,2)$ & $[[46,16,12]]_{7}^{\star}$ & 11 & $[11,16]$ & $1$
& 106 & 8 & 2 & $(1,2)$ & $[[60,6,20]]_{8}^{\star}$ & 19 & $[19,28]$ & $1$\\
41 & 7 & 2 & $(1,2)$ & $[[46,12,13]]_{7}^{\star}$ & 12 & $[12,18]$ & $1$
& 107 & 8 & 2 & $(1,2)$ & $[[62,22,15]]_{8}^{\star}$ & 14 & $[13,21]$ & $2$\\
42 & 7 & 2 & $(1,2)$ & $[[46,10,14]]_{7}^{\star}$ & 13 & $[13,19]$ & $1$
& 108 & 8 & 2 & $(1,2)$ & $[[62,20,16]]_{8}^{\star}$ & 15 & $[14,22]$ & $2$\\
43 & 7 & 2 & $(1,2)$ & $[[48,20,11]]_{7}^{\star}$ & 10 & $[10,15]$ & $1$
& 109 & 8 & 2 & $(1,2)$ & $[[62,16,17]]_{8}^{\star}$ & 16 & $[16,24]$ & $1$\\
44 & 7 & 2 & $(1,2)$ & $[[48,14,13]]_{7}^{\star}$ & 11 & $[12,18]$ & $1$
& 110 & 8 & 2 & $(1,2)$ & $[[62,14,18]]_{8}^{\star}$ & 17 & $[17,25]$ & $1$\\
45 & 7 & 2 & $(1,2)$ & $[[48,12,14]]_{7}^{\star}$ & 13 & $[13,19]$ & $1$
& 111 & 8 & 2 & $(1,2)$ & $[[62,10,19]]_{8}^{\star}$ & 18 & $[18,27]$ & $1$\\
46 & 7 & 2 & $(1,2)$ & $[[48,6,16]]_{7}^{\star}$ & 15 & $[15,22]$ & $1$
& 112 & 8 & 2 & $(1,2)$ & $[[62,8,20]]_{8}^{\star}$ & 19 & $[19,28]$ & $1$\\
47 & 7 & 2 & $(1,2)$ & $[[50,16,13]]_{7}^{\star}$ & 12 & $[12,18]$ & $1$
& 113 & 8 & 2 & $(1,2)$ & $[[64,22,16]]_{8}^{\star}$ & 15 & $[14,22]$ & $2$\\
48 & 7 & 2 & $(1,2)$ & $[[50,10,15]]_{7}^{\star}$ & 14 & $[14,21]$ & $1$
& 114 & 8 & 2 & $(1,2)$ & $[[64,16,18]]_{8}^{\star}$ & 17 & $[16,25]$ & $2$\\
49 & 7 & 2 & $(1,2)$ & $[[50,8,16]]_{7}^{\star}$ & 15 & $[15,22]$ & $1$
& 115 & 8 & 2 & $(1,2)$ & $[[64,12,19]]_{8}^{\star}$ & 18 & $[18,27]$ & $1$\\
50 & 7 & 2 & $(1,2)$ & $[[52,18,13]]_{7}^{\star}$ & 12 & $[12,18]$ & $1$
& 116 & 8 & 2 & $(1,2)$ & $[[64,10,20]]_{8}^{\star}$ & 19 & $[19,28]$ & $1$\\
51 & 7 & 2 & $(1,2)$ & $[[52,16,14]]_{7}^{\star}$ & 13 & $[13,19]$ & $1$
& 117 & 8 & 2 & $(1,2)$ & $[[66,24,16]]_{8}^{\star}$ & 15 & $[14,22]$ & $2$\\
52 & 7 & 2 & $(1,2)$ & $[[52,12,15]]_{7}^{\star}$ & 14 & $[14,21]$ & $1$
& 118 & 8 & 2 & $(1,2)$ & $[[66,18,18]]_{8}^{\star}$ & 17 & $[16,25]$ & $2$\\
53 & 7 & 2 & $(1,2)$ & $[[52,10,16]]_{7}^{\star}$ & 15 & $[15,22]$ & $1$
& 119 & 8 & 2 & $(1,2)$ & $[[68,20,18]]_{8}^{\star}$ & 17 & $[16,25]$ & $2$\\
54 & 7 & 2 & $(1,2)$ & $[[54,14,15]]_{7}^{\star}$ & 14 & $[14,21]$ & $1$
& 120 & 8 & 2 & $(1,2)$ & $[[70,22,18]]_{8}^{\star}$ & 17 & $[16,25]$ & $2$\\
55 & 7 & 2 & $(1,2)$ & $[[54,12,16]]_{7}^{\star}$ & 15 & $[15,22]$ & $1$
& 121 & 8 & 3 & $(2,3)$ & $[[81,59,8]]_{8}^{\diamond}$ & 7 & $[7,11]$ & $1$\\
56 & 7 & 2 & $(1,2)$ & $[[54,6,18]]_{7}^{\star}$ & 17 & $[17,25]$ & $1$
& 122 & 8 & 3 & $(2,3)$ & $[[87,65,8]]_{8}^{\diamond}$ & 7 & $[7,11]$ & $1$\\
57 & 7 & 2 & $(1,2)$ & $[[56,16,15]]_{7}^{\star}$ & 14 & $[14,21]$ & $1$
& 123 & 8 & 3 & $(2,3)$ & $[[87,57,10]]_{8}^{\diamond}$ & 9 & $[9,15]$ & $1$\\
58 & 7 & 2 & $(1,2)$ & $[[56,14,16]]_{7}^{\star}$ & 15 & $[15,22]$ & $1$
& 124 & 8 & 3 & $(2,3)$ & $[[87,51,12]]_{8}^{\diamond}$ & 11 & $[11,18]$ & $1$\\
59 & 7 & 2 & $(1,2)$ & $[[64,22,16]]_{7}^{\star}$ & 15 & $[14,22]$ & $2$
& 125 & 8 & 3 & $(2,3)$ & $[[93,73,7]]_{8}^{\diamond}$ & 6 & $[6,10]$ & $1$\\
60 & 8 & 2 & $(1,2)$ & $[[46,16,12]]_{8}^{\star}$ & 11 & $[11,16]$ & $1$
& 126 & 8 & 3 & $(2,3)$ & $[[93,71,8]]_{8}^{\diamond}$ & 7 & $[7,11]$ & $1$\\
61 & 8 & 2 & $(1,2)$ & $[[46,12,13]]_{8}^{\star}$ & 11 & $[12,18]$ & $1$
& 127 & 8 & 3 & $(2,3)$ & $[[93,67,9]]_{8}^{\diamond}$ & 8 & $[8,13]$ & $1$\\
62 & 8 & 2 & $(1,2)$ & $[[46,0,19]]_{8}^{\star}$ & 15 & $[16,24]$ & $3$
& 128 & 8 & 3 & $(2,3)$ & $[[93,63,10]]_{8}^{\diamond}$ & 9 & $[9,15]$ & $1$\\
63 & 8 & 2 & $(1,2)$ & $[[48,18,12]]_{8}^{\star}$ & 11 & $[11,16]$ & $1$
& 129 & 8 & 3 & $(2,3)$ & $[[93,57,12]]_{8}^{\diamond}$ & 11 & $[11,18]$ & $1$\\
64 & 8 & 2 & $(1,2)$ & $[[48,14,13]]_{8}^{\star}$ & 12 & $[12,18]$ & $1$
& 130 & 8 & 3 & $(2,3)$ & $[[99,73,9]]_{8}^{\diamond}$ & 8 & $[8,13]$ & $1$\\
65 & 8 & 2 & $(1,2)$ & $[[48,12,14]]_{8}^{\star}$ & 13 & $[13,19]$ & $1$
& 131 & 8 & 3 & $(2,3)$ & $[[99,69,10]]_{8}^{\diamond}$ & 9 & $[9,15]$ & $1$\\
\rule[-5.7pt]{0pt}{5.7pt}66 & 8 & 2 & $(1,2)$ & $[[48,8,15]]_{8}^{\star}$ & 12 & $[14,21]$ & $1$
& 132 & 8 & 3 & $(2,3)$ & $[[99,63,12]]_{8}^{\diamond}$ & 11 & $[11,18]$ & $1$\\
\noalign{\hrule height 0.75pt}
\end{tabular*}
\endgroup
\par\vspace{6pt}
\begin{minipage}{\linewidth}
\footnotesize
\textit{Note.} The superscripts $\star$ and $\diamond$ indicate QECCs derived from Corollary \ref{theorem-spec1} (1) and (2), respectively. The notation $d_0$ denotes $\min\{(N-i+1)d_i\mid 1\leq i\leq N\}$. The symbols $d_{\mathrm L}$ and $d_{\mathrm U}$ denote, respectively, the lower and upper bounds on the largest possible minimum distance of QECCs with the same alphabet size, length, and dimension, as listed in Grassl's database~\cite{Grassl2024Bounds}.
\end{minipage}
\end{table}

\section{Conclusion}\label{conclusion}
In this paper, we provided the first exact characterization of the conditions under which the minimum distance lower bound $\min\{D_{i}(A)d_{i}\mid 1\leq i\leq N\}$ for MP codes is attained or strictly exceeded. Specifically, we established a necessary and sufficient condition for $d_{\mathcal{C}(A)}=\min\{D_i(A)d_i\mid 1\leq i\leq N\}$, which is equivalent to deriving a necessary and sufficient condition for $d_{\mathcal{C}(A)}>\min\{D_i(A)d_i\mid 1\leq i\leq N\}$.
Using MP codes with $\tau$-optimal defining ($\tau$-OD) matrices, we proposed a new method for constructing QECCs with minimum distance strictly greater than $\min\{(N-i+1)d_i\mid 1\leq i\leq N\}$. This method yielded $132$ QECCs whose minimum distances exceed the corresponding best-known lower bounds in Grassl's database \cite{Grassl2024Bounds} by one, two, or three.

\section*{Acknowledgment}
The work of Meng Cao was supported by the National Natural Science Foundation of China under Grant 12401684.
The work of Kun Zhou was supported by the National Natural Science Foundation of China under Grant 12401040.

\section*{Declaration of competing interest}
The authors declare that they have no known competing financial interests or personal relationships that could have appeared to
influence the work reported in this paper.

\section*{Data availability statement}
No data was used for the research described in this paper.

\end{document}